\documentclass[letterpaper]{article}

\usepackage[T1]{fontenc}

\usepackage{geometry}
\usepackage{setspace}
\usepackage{amsmath,amssymb}
\usepackage{bm}
\usepackage{multirow}
\usepackage{xcolor}
\usepackage{subcaption}
\usepackage{url}
\newenvironment{widetext}{}{}

\usepackage[style=chem-acs,doi=true,autocite=superscript]{biblatex}
\usepackage{graphicx}
\usepackage{float}
\usepackage{placeins}
\newfloat{scheme}{htbp}{los}
\floatname{scheme}{Scheme}
\floatname{chart}{Chart}
\newfloat{graph}{htbp}{loh}

\usepackage{chemformula} 
\usepackage[version = 4]{mhchem} 

\usepackage{authblk}
\author[1]{Prapti Kakkar}
\affil[1]{Ames National Laboratory, and Department of Chemical and Biological Engineering, Iowa State University, Ames, Iowa 50011, United States}
\author[2]{Alex Travesset*}
\affil[2]{  Department of Physics and Astronomy\\
  Iowa State University and Ames National laboratory \\
  Ames, IA, 50011}

\title{Electrostatics with a Dielectric Function: Universal Modification of the Coulomb Law at Short Distances}
\date{*Email: trvsst@ameslab.gov}

\begin{document}

\maketitle

\begin{abstract}
We derive the explicit analytical form of the Coulomb law between $N$ charges of arbitrary radius in a general solvent implicitly described by a longitudinal dielectric function $\epsilon_l(k)$. We show that it accurately describes simulations of the potential of mean force of cations and anions of different radius in (SPC/E) water. We  demonstrate that at distances below a few solvent radiuses ($\sim 1$ nm for water), the Coulomb law contains universal oscillatory terms (including a monotonic decay as the limit of an infinite wavelength). Our results provide a natural description of ionic solutions in terms of free charges (ions with their hydration shell) and dipoles (Bjerrum pairs).
\end{abstract}


\section{Introduction}
Charge interactions in a medium are most often described by a dielectric constant $\varepsilon_w$, Yet, in general, the dielectric response is given by {\em the longitudinal dielectric function} $\epsilon_l(k)$\cite{Hansen2003}, from which the dielectric constant $\varepsilon_w$ is just the long-wavelength limit, $\varepsilon_w = \lim_{k\rightarrow 0} \epsilon_l(k)$. As shown in, for example, Ref.~\cite{kakkarWaterDielectricFunction2025}, the consideration of $\epsilon_l(k)$ for point charges goes beyond a simple rescaling of the vacuum permittivity and modifies the functional dependence of Coulomb law with additional oscillatory terms.

Oscillatory terms have been present in earlier works. For example, in the approximate solution of polar site models with a longitudinal dielectric function in Ref.~\cite{raineriStaticLongitudinalDielectric1992} or Ref.~\cite{kornyshevOverscreeningPolarLiquid1997}, which considered several parameterizations of $\epsilon_l(k)$ and computed the resulting electric potential. Yet, all these previous studies relied on specific choices of $\epsilon_l(k)$, leaving open the question of whether oscillation in the electric potential is a universal feature or a result of the specific functional forms used for $\epsilon_l(k)$, and wether it extends to charges of finite radius.

The goal for this paper is to develop the electrostatics of general charges and provide the general form for the potential and electrostatic potential energy within a medium described by a general longitudinal dielectric function $\epsilon_l(k)$. The interaction of two charges in a medium is properly described by the potential of mean force (pmf). In water, the pmf has been calculated for different force fields, see, for example Ref.~\cite{Hess2006,Fennell2009}, and consists of the Coulomb law with a dielectric constant $\varepsilon_w$ superimposed to oscillatory terms dying off 
at distances larger than 1 nm, see Fig.~\ref{main:fig:u_el:full}. It is appealing to identify $\epsilon_l(k)$ as the origin for these oscillations. Indeed, it should be expected that approximating the medium as a continuum will no longer be accurate on scales of a few solvent molecular diameters. For water, which we use as a concrete example here, this characteristic short-distance length is about 1 nm. 

The dielectric function $\epsilon_l(k)$ for water was first reported in Ref.~\cite{Bopp1996} by a combination of simulations and neutron scattering experiments. Ref.~\cite{kakkarWaterDielectricFunction2025} has provided it for the SPC/E\cite{Berendsen1987} model and more recently, Ref.~\cite{shevyComparisonDielectricFunction2026} has provided a comparison using the most popular p-point water models, showing significant differences among them. Regardless of the model used, $\epsilon_l(k)$ satisfies general properties; it is real for $k$ real, its zeros must have a non-zero imaginary component and should be invariant under parity(we do not consider chiral solvents). If the assumption is made that $\epsilon_l(k)$ is analytical, then the results presented here are ``universal''; different models will change parameters, but not the functional form of the resulting Coulomb interaction. Here we include the case of a monotonic decay as the limit of an oscillatory term with an infinite wavelength.

\begin{figure}
    \centering
    \includegraphics[width=0.7\textwidth]{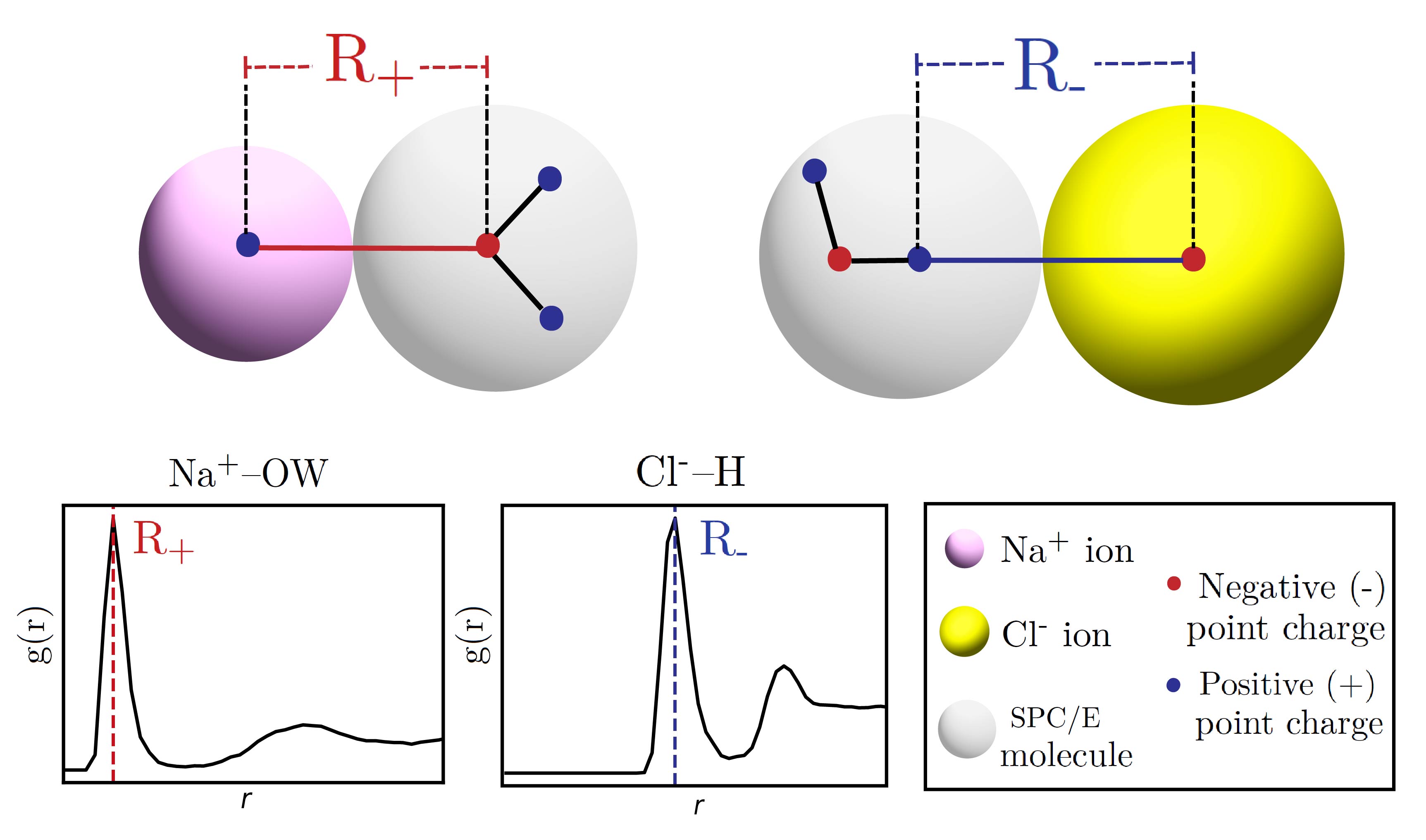}
    \caption{Example of Na$^+$ and Cl$^-$ and water (3-point model). The radius $R_+,R_-$ is basically equivalent to the first peak of the pair correlation function $g(r)$ (pcf).}
    \label{main:fig:cartoon}
\end{figure}

Such short distance modifications have very important consequences. It will, for example, affect salt activity coefficients~\cite{levyIonicActivityConcentrated2020} when the Debye length reaches 1 nm, that is, above 0.1 M, which is the point where Debye-Huckel theory\cite{DebyeHuckel1923} starts to break down\cite{GuerreroGarcia2010,
kjellanderMultipleDecaylengthExtension2020}. There is recent progress in this area, as Ref.~\cite{chenNonlocalDielectricResponse2025} has extended the Dressed Ion Theory\cite{kjellanderMultipleDecaylengthExtension2020, Kjellander1998}, which describes charges of finite diameter $a$ interacting in a medium of dielectric constant $\varepsilon_w$ at all concentrations, to consider a general longitudinal dielectric function $\varepsilon_l(k)$ instead.

There is significant literature on the subject, but this paper does not attempt to provide a historical account of the subject, which is already available in a recent paper,  Ref.~\cite{chenNonlocalDielectricResponse2025}. It is however, pertinent to clarify in more detail the relationship of our study to the most recent previous work. Therefore, we discuss the main results of Ref.~\cite{kakkarWaterDielectricFunction2025} and Ref.~\cite{chenNonlocalDielectricResponse2025} that have been published simultaneously, in the context of our study. We also provide a discussion of all the assumptions implicit in the derivations of our results. We then present a derivation of the formalism and compare the results with simulations with SPC/E water\cite{Berendsen1987}. 

\begin{figure}[ht]
    \centering
    \includegraphics[width=0.7\textwidth]{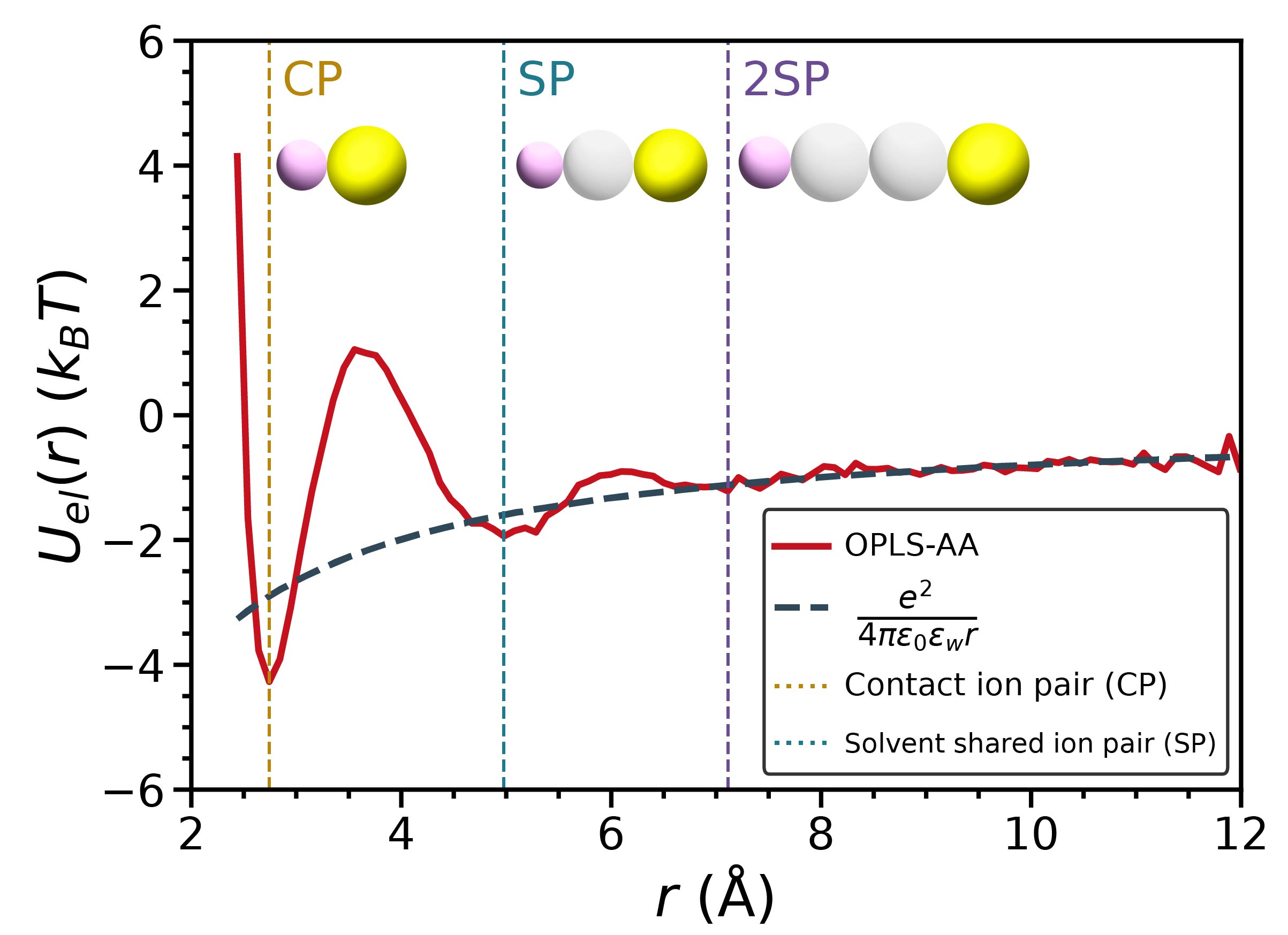}
    \caption{$U_{el}$ for OPLS-AA. Illustrating Contact Pairs (CP), Shared Pairs (SP) and two Shared Pairs (2SP).}
    \label{main:fig:u_el:full}
\end{figure}

\subsection{Relation to Previous Work}\label{Sect:Intro:SubSect:Previous}

Ref.~\cite{kakkarWaterDielectricFunction2025} has recently shown that for {\em point charges} interacting in a medium described by a dielectric function $\epsilon_l(k)$, the Coulomb potential energy for two charges of valence $Q_1,Q_2$ has the {\em the exact form}
\begin{equation}\label{Eq:Coulomb:no_radius}
U_{el}=\frac{e^2 Q_1 Q_2}{4\pi \varepsilon_0 r}\left(\frac{1}{\varepsilon_w} + \sum_{j} \xi_j \bar{q}_{1,j} \bar{q}_{2,j} e^{-\kappa_j r}\cos(\nu_j r+\beta_j)\right) 
\end{equation}
where $j$ runs over all zeros of $\epsilon_l(k)$ in the complex plane, which necessarily contain an imaginary component. The actual expression of the parameters $\xi_j, \bar{q}_j, \cdots$ is provided below, see Eq.~\ref{Eq:Coulomb_params}. This formula is valid only for point charges, so the main question addressed in this paper is whether a similar formula can be derived for real charges, with a finite radius.

The electric potential in Ref.~\cite{chenNonlocalDielectricResponse2025} is computed from
\begin{equation}\label{Eq:phi_r_ext}
    \phi(r)=\left(\frac{1}{4\pi \varepsilon_0} \right)\frac{2}{\pi}\int_0^{\infty}\frac{dk}{\epsilon_l(k)}\frac{\sin(kr)}{kr}
     \hat{\varrho}_0(k)
\end{equation}
where $\hat{\varrho_0}(k)$, denoted as $\rho_{k}^{ext}$ in their paper, is the charge distribution in ${\bm k}$-space (test charge). This formula implicitly assumes that solvent exists everywhere in space, including the inside of the charge. For strict point charges, which have zero volume, Eq.~\ref{Eq:phi_r_ext} remains correct and Eq.~\ref{Eq:Coulomb:no_radius} is recovered, but for finite charges it is unclear how Eq.~\ref{Eq:phi_r_ext} may apply.

In fact, problems with Eq.~\ref{Eq:phi_r_ext} can be seen from more general arguments. If, as a concrete example, we consider a solvent consisting of rigid (non-polarizable) particles, by Gauss law the electric field outside the ion is independent of the actual form chosen for the spherically symmetric charge distribution $\hat{\varrho_0}(k)$, so the polarization ${\bf P}$ will also be the same and therefore so will the electric potential $\phi(r)$. In other words, the electric potential should be independent of the the actual form describing the charge distribution within the ions.

Ref.~\cite{chenNonlocalDielectricResponse2025} provides calculated electric potentials with different forms of $\rho_{k}^{ext}$, a point charge (PC) the Born approximation (BS) modeling the charge as a spherical shell of radius $r$, or a more continuous distribution (SBS model). Application of Eq.~\ref{Eq:phi_r_ext} for these three different test charges, with the same radius, gives different values of the potential, which are shown in their Figure 6. However, from the above considerations, the electric potential should be the same for all three models. Anticipating some of our results, we show that excluding the solvent from the interior of the charges gives a modified formula for Eq.~\ref{Eq:phi_r_ext} that becomes independent of the actual charge distribution, in agreement with our general arguments.

\subsection{Scope and Approximation of this paper}\label{Sect:Intro:SubSect:Scope}

The scope of the paper is to characterize the electrostatics of ${\cal N}$ fixed charges with finite radius in a medium described by a longitudinal dielectric function $\epsilon_l(k)$ and derive the {\em exact form of the Coulomb law}.

Here we enumerate the assumptions on which our results are based: 
\begin{itemize}
\item {\em Linear Response:} Non-linear response terms are not considered.
\item {\em Solvent is Rigid:} The molecular polarizability of the solvent is zero. 
\item {\em Molecular Polarizability is zero inside the Charges}: Rigidity also extends to the charges.
\item {\em Longitudinal dielectric function $\epsilon_l(k)$ is analytical} in the finite complex plane, except for a finite number of poles.
\item{Sharp exclusion of the dielectric response within the charge region.}
\end{itemize}

The assumption that both solvent and charges are rigid is a considerable simplification when comparing results against experiments. Yet, for simulations using the most popular water point models, such as SPC/E, our assumptions are likely to describe these ssytems with almost no approximations. In addition, the assumption that $\epsilon_l(k)$ is analytical is most probably accurate. Assumptions of sharp exclusion are also very minor, as our study is taken at high temperatures, where wave function superpositions are likely to be negligible.

The charges considered in our study are kept at fixed positions, so it is beyond the scope for this paper to derive general expressions for electrolyte solutions.

\section{Results and discussion}\label{Sect:Results_nd_discussion}

\subsection{Formalism}\label{Sect:Form}

The relation between polarization ${\bm P}({\bm r})$ and electric field ${\bm E}({\bm r})$, with ${\bm E}_0({\bm r})$ an external field, is\cite{Neumann1983a}
\begin{equation}
    {\bm E}({\bm r})={\bm E}_0({\bm r})-\frac{{\bm P}({\bm r})}{3 \varepsilon_0}+\int_{|{\bm r}-{\bm r}^{\prime}|>r_0} d{\bm r}^{\prime} {\bm T}({\bm r}-{\bm r}^{\prime}) {\bm P}({\bm r}^{\prime}) 
\end{equation}
where $\varepsilon_0$ is the permittivity of free space,  $ T_{ij}({\bm r})=\frac{1}{4\pi \varepsilon_0} \partial_i \partial_j \left( \frac{1}{r} \right)$ and $r_0$ is a small (basically infinitesimal) radius. The external electric field is created by a general charge distribution $\hat{\varrho}_0(k)$ (in $k$-space), such that $\hat{\varrho}_0(0)=eQ$. The displacement vector is 
\begin{equation}
    D(k)=-i\frac{{\bm k}}{k^2}\hat{\varrho}_0(k) \ .
\end{equation}
The polarization is (hereon, $d\hat{\bm k}=\frac{d{\bm k}}{(2\pi)^3}$.)
\begin{eqnarray}\label{Eq:polarization_naive}
    {\bm P}({\bm r}) &=& \int d\hat{\bm k} e^{i{\bm k}\cdot {\bm r}} \frac{1-\epsilon_l(k)}{\epsilon_l(k)}\hat{\rho}_0(k)\frac{i {\bm k}}{k^2+\delta^2}
    \\\nonumber
    &=&\int d{\bm r}^{\prime} \chi_l({\bm r}-{\bm r}^{\prime}) {\bm D}({\bm r}^{\prime})
\end{eqnarray}
with $\delta$ and infinitesimal quantity, that is taken to zero after the integral is done. Also
\begin{equation}
    \chi_l({\bm r})=\int d\hat{\bm k} e^{i{\bm k}\cdot {\bm r}} \frac{\epsilon_l(k)-1}{\epsilon_l(k)}
\end{equation}
This formula describes a homogeneous solvent, so it implicitly assumes that the dielectric function exists in the interior of the charges also. This is fixed by defining, instead\cite{Kornyshev1978} 
\begin{eqnarray}
    \chi_{l,1}({\bm r},{\bm r}^{\prime})&=&\vartheta(r-R)\vartheta(r^{\prime}-R)\chi_l({\bm r}-{\bm r}^{\prime})
    \\\nonumber
    &=&\vartheta(r-R)(1-\vartheta(R-r^{\prime})) \chi_l({\bm r}-{\bm r}^{\prime}) \ ,
\end{eqnarray}
where $\vartheta(r)$ is the Heaviside theta function. This function also ensures that the polarization inside the ion is zero, consistent with our assumptions. The value $R$ defines a sphere around the charge where the polarization is zero. We will discuss  its actual value later on.

The polarization for $r>R$ is
\begin{eqnarray}
     {\bm P}({\bm r}) &=& \int d{\bm r}^{\prime} \chi_{l,1}({\bm r},{\bm r}^{\prime}) {\bm D}({\bm r}^{\prime}) 
     \\\nonumber
     &=&  \int d{\bm r}^{\prime} \chi_{l,1}({\bm r},{\bm r}^{\prime}) \int d\hat{\bm k} e^{i{\bm k}\cdot {\bm r}^{\prime}} {\bm D}({\bm k})
     \\\nonumber
     &=&\int d\hat{\bm k} \int d{\bm r}^{\prime} e^{i{\bm k}\cdot {\bm r}^{\prime}} \chi_{l,1}({\bm r},{\bm r}^{\prime}) {\bm D}({\bm k})
     \\\nonumber
     &=&\int d\hat{\bm k} \hat{\chi}_{l,1}({\bm r},{\bm k}) {\bm D}({\bm k})
\end{eqnarray}
It is
\begin{eqnarray}
    \hat{\chi}_{l,1}({\bm r},{\bm k})&=&\int d{\bm r}^{\prime} e^{i{\bm k}\cdot {\bm r}^{\prime}}\chi_{l,1}({\bm r},{\bm r}^{\prime}) 
    \\\nonumber
    &=&e^{i{\bm k}\cdot {\bm r}}\frac{\epsilon_l(k)-1}{\epsilon_l(k)}-
    \\\nonumber
    &-&4\pi R^2 \int d\hat{\bm q} e^{i{\bm q}\cdot {\bm r}}\frac{j_1(|{\bm q}{\bm k}|R)}{|{\bm q}-{\bm k}|} \frac{\epsilon_l(q)-1}{\epsilon_l(q)} \ ,
\end{eqnarray}
where $j_1(x)$ is the spherical Bessel function of order 1. This leads to
\begin{eqnarray}
    {\bm P}({\bm r}) &=&\int d\hat{\bm k} e^{i{\bm k}\cdot {\bm r}}\frac{\epsilon_l(k)-1}{\epsilon_l(k)} {\bm D}({\bm k})-
    \\\nonumber
    &-&4\pi R^2 \int d\hat {\bm k} {\bm D}({\bm k}) \int d\hat{\bm q} e^{i{\bm q}\cdot {\bm r}}\frac{j_1(|{\bm q}-{\bm k}|R)}{|{\bm q}-{\bm k}|} \times
    \\\nonumber
    &\times&\frac{\epsilon_l(q)-1}{\epsilon_l(q)}
\end{eqnarray}
Using all the formulas above, it is possible to express the polarization,
Eq.~\ref{Eq:polarization_naive} as
\begin{eqnarray}\label{Eq:polarization}
     {\bm P}({\bm r}) &=& -\nabla\left( \int d\hat{\bm k} e^{i{\bm k}\cdot {\bm r}}\frac{\epsilon_l(k)-1}{\epsilon_l(k)} \frac{e Q}{k^2+\delta^2} \frac{\sin(k R)}{k R} \right)
     \nonumber \\
     &\equiv& -\varepsilon_0\nabla  \Psi({\bm r}) \ ,
\end{eqnarray}
For the sake of clarity, several steps in he derivation have been omitted, but the complete details are provided in SI. 
 
We reach the exact result that the polarization is ``universal'' with respect to $\hat{\varrho}_0(k)$, i.e. independent of the actual charge distribution (Gauss law), according to the substitution
\begin{equation}\label{Eq:substitution}
    \hat{\varrho}_0(k) \rightarrow \hat{\varrho}_0(0)\frac{\sin(k R)}{k R} =eQ\frac{\sin(k R)}{k R}\equiv \hat{\varrho}_S(k)
\end{equation}
where $\hat{\varrho}_S(k)$ defines the ``universal charge density'', a uniform charge on a spherical shell of radius $R$. 

From $\varepsilon_0{\bm E}({\bm r})={\bm D}({\bm r})-{\bm P}({\bm r})$, we obtain 
\begin{eqnarray}
   \phi({\bm r})=\frac{1}{\varepsilon_0}\left(\phi_0({\bf r})-\Psi({\bm r}) \right) \ ,
\end{eqnarray}
where ${\bm E}_0(r)=-\nabla\phi_0(r)$. Evaluation of $\Psi$, defined Eq.~\ref{Eq:polarization}, by the theory of residues\cite{kakkarWaterDielectricFunction2025} gives the electric potential $\phi(r)$, where both the electric potential and the component of the displacement vector normal to the interface are continuous, so they satisfy all the necessary boundary conditions. The result is
\begin{widetext}
\begin{equation}\label{Eq:phi}
    \phi(r)=
    \left\{ 
        \begin{array}{ c c}
           \frac{e Q}{4\pi \varepsilon_0 r}\left(\frac{1}{\varepsilon_w}  + \sum_{j}\overline{q}_j \xi_j e^{-\kappa_j(r-R)}\cos(\nu_j (r-R)+\alpha_j) \right)  &   r \geq R \\ 
           \phi_0(r)-\phi_0(R)+ \frac{e Q}{4\pi \varepsilon_0 R}\left(\frac{1}{\varepsilon_w}+\sum_{j}\zeta_j \cos(\alpha_j)\right)   &   r \leq R
             \end{array}
    \right.
\end{equation}
\end{widetext}
It is worth noting that this potential differs from Eq.~\ref{Eq:Coulomb:no_radius}, i.e. point charges, as the decay starts at r=R. This dependence on $R$ is not present in Ref.~\cite{chenNonlocalDielectricResponse2025}. Furthermore, a similar charge distribution called the BS model or Born approximation is quite similar to the universal charge $\hat{\varrho}_S(k)$ defined here. We emphasize that in our case, this is not an approximation but the exact result describing any spherically symmetric charge distribution. Thus, all charge distributions in a rigid model give the same electric potential, in accordance to the Gauss law argument discussed in Eq.~\ref{Eq:phi_r_ext}.

For $r>>R+1/\kappa_j$ (for all j), $\phi(r)\approx \frac{e Q}{4\pi \varepsilon_0 \varepsilon_w r}$, the form of the potential for solvent as a continuum. The coefficients $\zeta_j=\xi_j \overline{q}_j$, $\alpha_j=\Theta_j+\omega_j$ are defined from 
\begin{eqnarray}\label{Eq:Coulomb_params}
   k_{s,j} &=& \nu_j + i \kappa_j
   \\\label{Eq:Coulomb_residue}
    \xi_j e^{i\Theta_j} &=& \frac{4}{k_{s,j}} \mbox{Res}\left(\frac{1}{\epsilon_l(k_{s,j})}\right)
    \\\label{Eq:Coulomb_new_charge}
    \overline{q}_{j} e^{i\omega_{j}} &=& \frac{\sin(k_{s,j}R)}{k_{s,j}R} e^{i k_{s,j} R} \quad , 
\end{eqnarray}
the sum in Eq.~\ref{Eq:phi} runs over all zeros of the dielectric function, i.e. $\epsilon_l(k_{s,j})=0$, $j=1\cdots$,
where Res$f(k_s)$ is the residue of $f$ corresponding to the pole at $k_s$.

We now compute the electrostatic free energy for 
${\cal N}$ charges at $\{{\bm r}_i\}_{i=1,\cdots {\cal N}}$ with radius $\{R_i\}_{i=1,\cdots,{\cal N}}$ it is
\begin{equation}\label{Eq:chi_N}
    \chi_{l,{\cal N}}({\bm r},{\bm r}^{\prime})=\overline{\vartheta}({\bm r},{\cal N})\overline{\vartheta}({\bm r}^{\prime},{\cal N})\chi_l({\bm r}-{\bm r}^{\prime}),
\end{equation}
with
\begin{equation}
    \overline{\vartheta}({\bm r},{\cal N})=1-\sum_{i=1}^{\cal N}\vartheta(R_i-|{\bm r}-{\bm r}_i|)
\end{equation}
so that
\begin{equation}\label{Eq:polarization_N}
    {\bm P}({\bm k})= \int d\hat{{\bm q}} \tilde{\chi}_{l,{\cal N}}({\bm k},{\bm q}) {\bm D}({\bm q}) \ .
\end{equation}
Here, $\tilde{\chi}_{l,{\cal N}}$ is the Fourier transform of $\chi_{l,{\cal N}}$, see Eq.~\ref{Eq:chi_N}. The Displacement vector is assumed to be
\begin{equation}\label{Eq:displacement_N}
    {\bm D}({\bm k})=-i\frac{\bm k}{k^2} \sum_{l=1}^{\cal N} e^{-i{\bm k}\cdot{\bm r}_l}\tilde{\varrho}_l(k) \ .
\end{equation}
Here $\hat{\varrho}_l(k)$ is the charge distribution for each particle. The electric field follows from 
\begin{equation}
    {\bm D}({\bm k)}=\varepsilon_0 {\bm E}({\bm k})+{\bm P}({\bm k}) \ .
\end{equation}
Using Eq.~\ref{Eq:polarization_N} above
\begin{equation}
    \varepsilon_0 {\bm E}({\bm k})=  \int d\hat{{\bm q}}\left[(2\pi)^3\delta({\bm k}-{\bm q})- \tilde{\chi}({\bm k},{\bm q}) \right]{\bm D}({\bm q}) \ ,
\end{equation}
which combined with Eq.~\ref{Eq:displacement_N} leads to
\begin{widetext}
\begin{eqnarray}\label{Eq:free_energy}
    {\cal F}_{el} &=& \frac{1}{2}\int d\hat{\bm k} {\bm D}(-{\bm k})\cdot {\bm E}({\bm k}) =  \frac{1}{2 \varepsilon_0}\sum_{j=1}^{\cal N} \sum_{n=1}^{\cal N} \int d\hat{\bm q} \int d\hat{\bm k} \left[(2\pi)^3\delta({\bm k}-{\bm q})- \tilde{\chi}({\bm k},{\bm q}) \right] \frac{({\bm k}\cdot{\bm q}) e^{i({\bm k}\cdot{\bm r}_j-{\bm q}\cdot{\bm r}_n)}}{(k^2+\delta^2)(q^2+\delta^2)} \tilde{\varrho}_j(k) \tilde{\varrho}_n(q) 
    \nonumber\\
    &=& U_{self}+\sum_{i=1}^{\cal N} \sum_{i>j} U_{el}(|{\bm r}_i-{\bm r}_j|)+\sum_{i=1}^{\cal N} \sum_{j,k} U_{el,3}({\bm r}_i,{\bm r}_j,{\bm r}_k) + \sum_{i=1}^{\cal N} \sum_{j,k,l} U_{el,4}({\bm r}_i,{\bm r}_j,{\bm r}_k, {\bm r}_l)\ .
\end{eqnarray}
\end{widetext}
The first term in the second line is the (Born) self-energy. The second term becomes a sum over pairs of charges, and, potentially, there are also three and four body contributions. The process of simplifying this equation into its final result is quite long and technical, so we refer the reader to the derivation presented in SI. Here we just quote the final result. Only self-energy and two body terms remain, and the electrostatic potential energy is
\begin{figure*}
    \centering
    \includegraphics[width=0.42\textwidth,trim={0.4cm 0.2cm 0.2cm 0.2cm},clip]{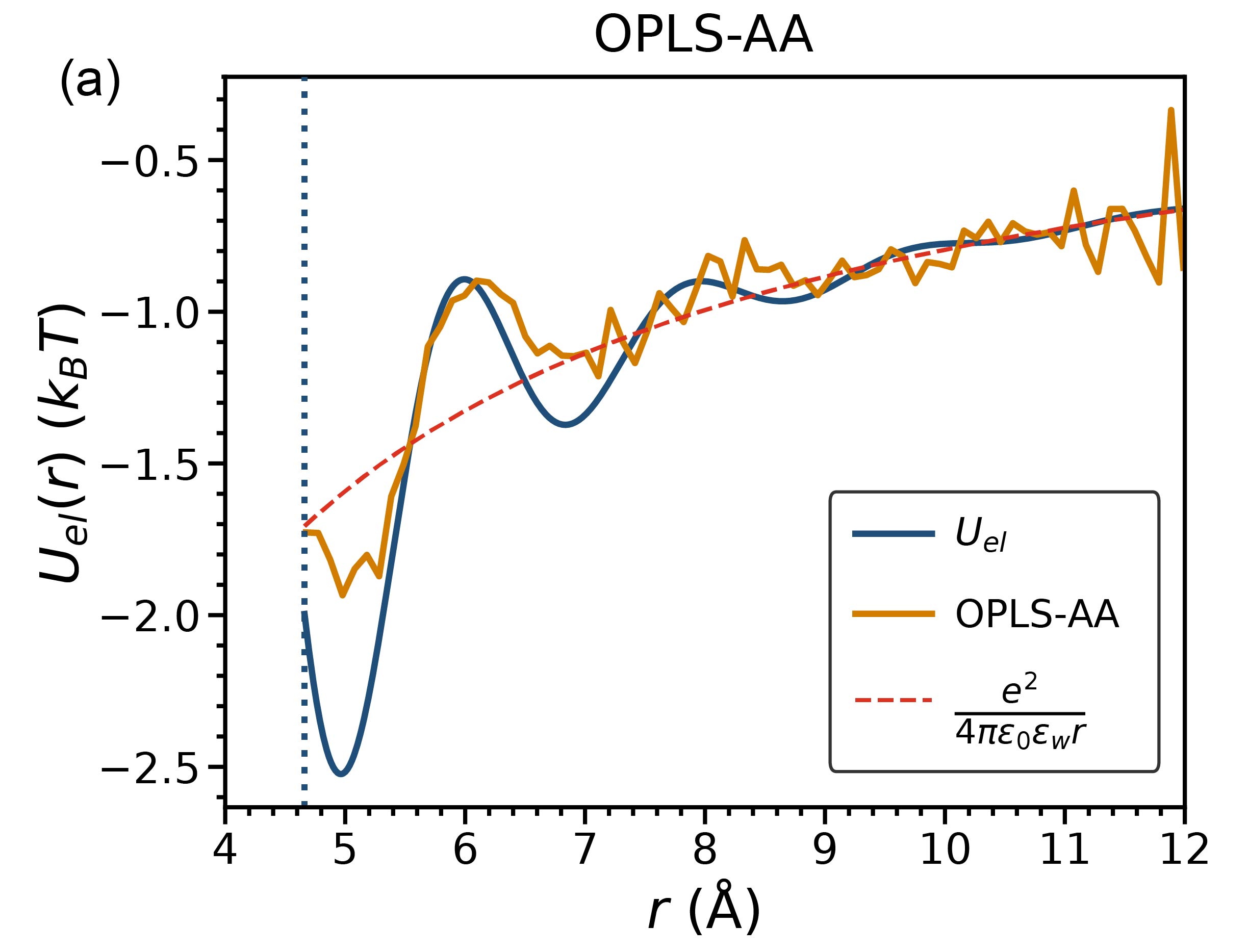}
    \hspace{0.02\textwidth}
    \includegraphics[width=0.42\textwidth,trim={0.2cm 0.2cm 0.4cm 0.2cm},clip]{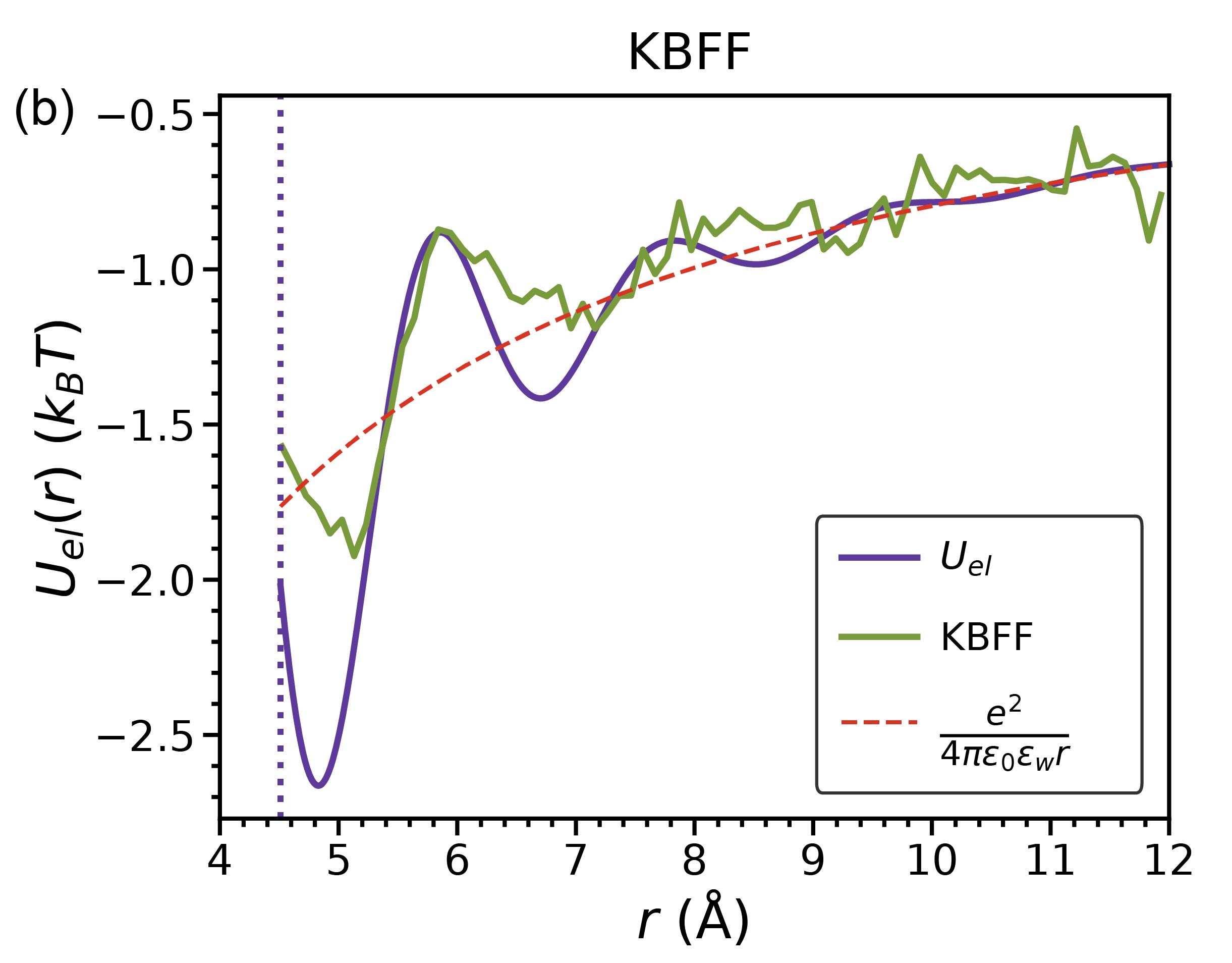}
    \vspace{0.08cm}
    \includegraphics[width=0.42\textwidth,trim={0.4cm 0.2cm 0.2cm 0.2cm},clip]{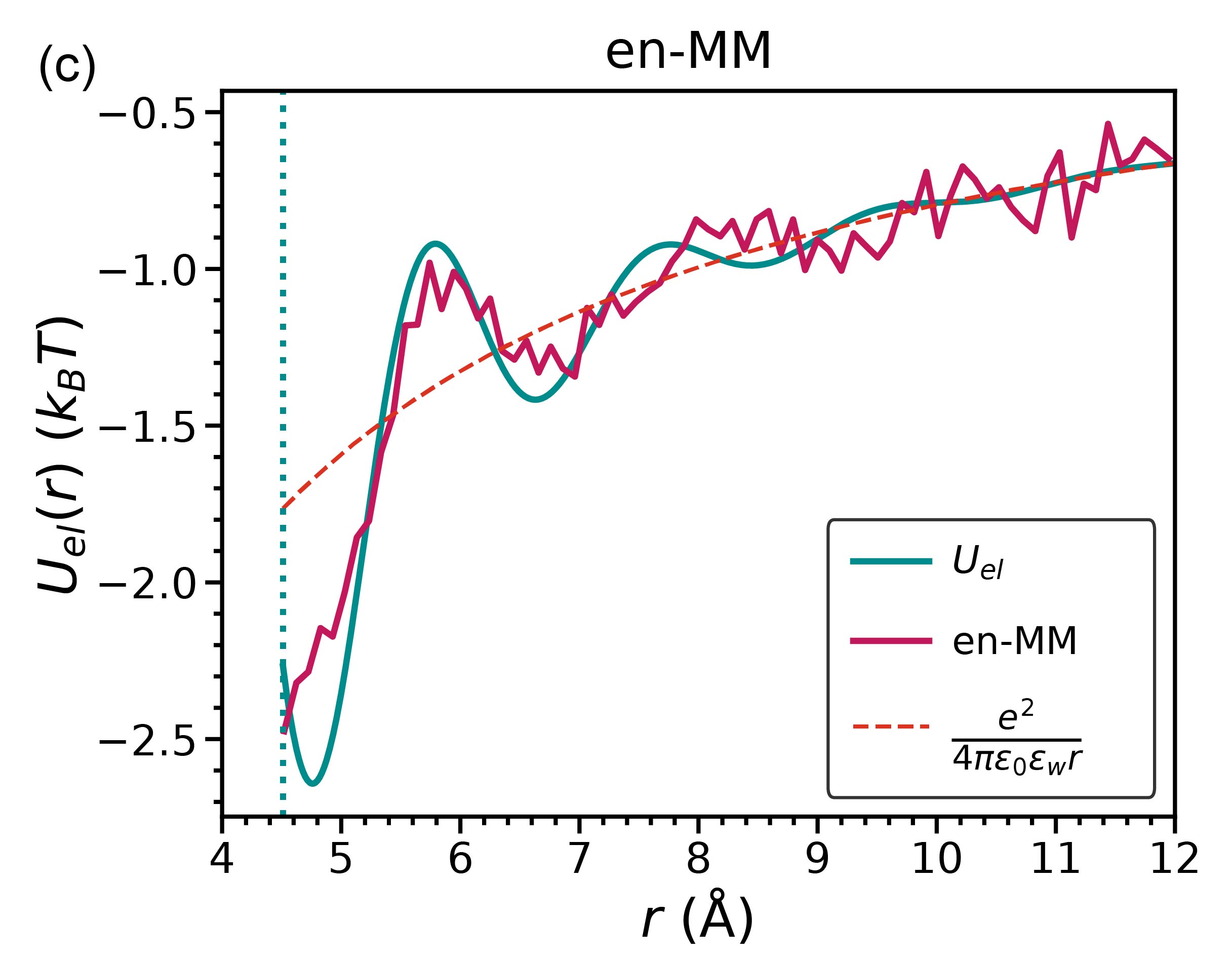}
    \hspace{0.02\textwidth}
    \includegraphics[width=0.42\textwidth,trim={0.2cm 0.2cm 0.4cm 0.2cm},clip]{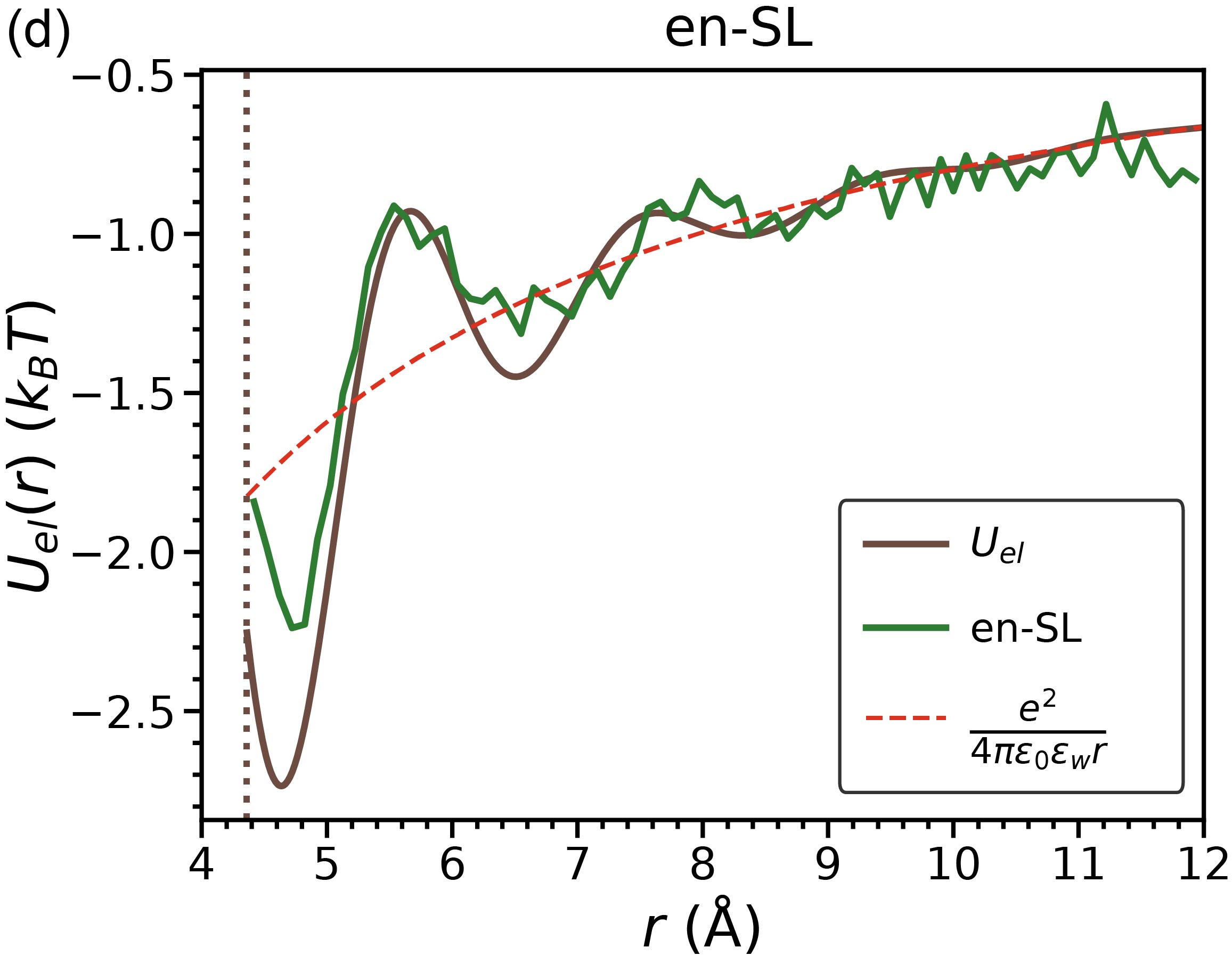}
    \caption{$U_{el}(r)$ with parameters in Eq.~\ref{Eq:actual:params}, from MD compared with Eq.~\ref{Eq:U_el}. (a) OPLS-AA\cite{Jorgensen1996}, (b) KBFF\cite{weerasingheKirkwoodBuffDerived2003}, (c) enMM, and (d) enSL.}
    \label{fig:u_el}
\end{figure*}
\begin{widetext}
\begin{eqnarray}\label{Eq:U_el}
    U_{el}(r) &=& \frac{1}{2 \pi \varepsilon_0 r}\lim_{\delta \rightarrow 0}\int^{\infty}_{-\infty} \frac{dk}{2\pi i} e^{ik r} \frac{k}{\epsilon_l(k)(k^2+\delta^2)} \tilde{\varrho}_{S,1}(k)\tilde{\varrho}_{S,2}(k) 
    \nonumber\\
    &=&
     \frac{e^2 Q_1 Q_2}{4\pi \varepsilon_0 r}\left(\frac{1}{\varepsilon_w} + \sum_{j} \xi_j \bar{q}_{1,j} \bar{q}_{2,j} e^{-\kappa_j(r-R_1-R_2)}\cos(\nu_j(r-R_1-R_2)+\beta_j)\right)\stackrel{\mbox{r large}}{\approx}  \frac{e^2 Q_1 Q_2}{4\pi \varepsilon_0 \varepsilon_w r}
\end{eqnarray}
This result is exact, in the sense that besides the general assumptions described in Sect.~\ref{Sect:Intro:SubSect:Scope}, no other approximations or assumptions have been used. Once again, we note that the electrostatic energy is independent of the actual charge $\hat{\varrho}_0(k)$, which is replaced by the universal charge $\hat{\varrho}_S(k)$.
\end{widetext}

The parameters are the same as in Eq.~\ref{Eq:Coulomb_params} and 
$\beta_j=\Theta_j+\omega_{1,j}+\omega_{2,j}$.The pmf $U_{PMF}(r)$ is given by 
\begin{equation}\label{Eq:pmf}
    U_{PMF}(r)=U_{el}(r)-k_B T \log(4\pi r^2) + U_{LJ}(r) +U_0
\end{equation}
where $U_{LJ}$ the Lennard-Jones potential between the two charges, $U_0$ is a constant,  and the $\log$-term accounts for thermal entropic forces pulling the two charges apart\cite{Hess2006}.

Eq.~\ref{Eq:phi} and Eq.~\ref{Eq:U_el} depend on $R$, which we have yet to determine. As illustrated in  Fig.~\ref{main:fig:cartoon}, 
the obvious choice is the smallest distance at which water molecules will be polarized by the ion electric field. Therefore this radius is the first maximum in the center to oxygen pair correlation function for cations and the center to proton for anions, so it is equivalent to the {\em first} hydration radius. It can also be computed analytically by minimizing the separation between a single ion and a water molecule, see Table~\ref{tab:ion_pairs} and SI. For very small ions, where the first hydration shell becomes completely static and immobile, the second hydration shell will need to be used. We provide an example of this situation in Sect.~\ref{SubSec:Dicussion}.

Note that contact pairs, see Fig.~\ref{main:fig:u_el:full}, where cations and ions are in direct contact, cannot be described by Eq.~\ref{Eq:U_el} and must be considered as a separate species of dipoles, i.e Bjerrum pairs.

\begin{figure*}
    \centering
    \includegraphics[width=0.9\textwidth]{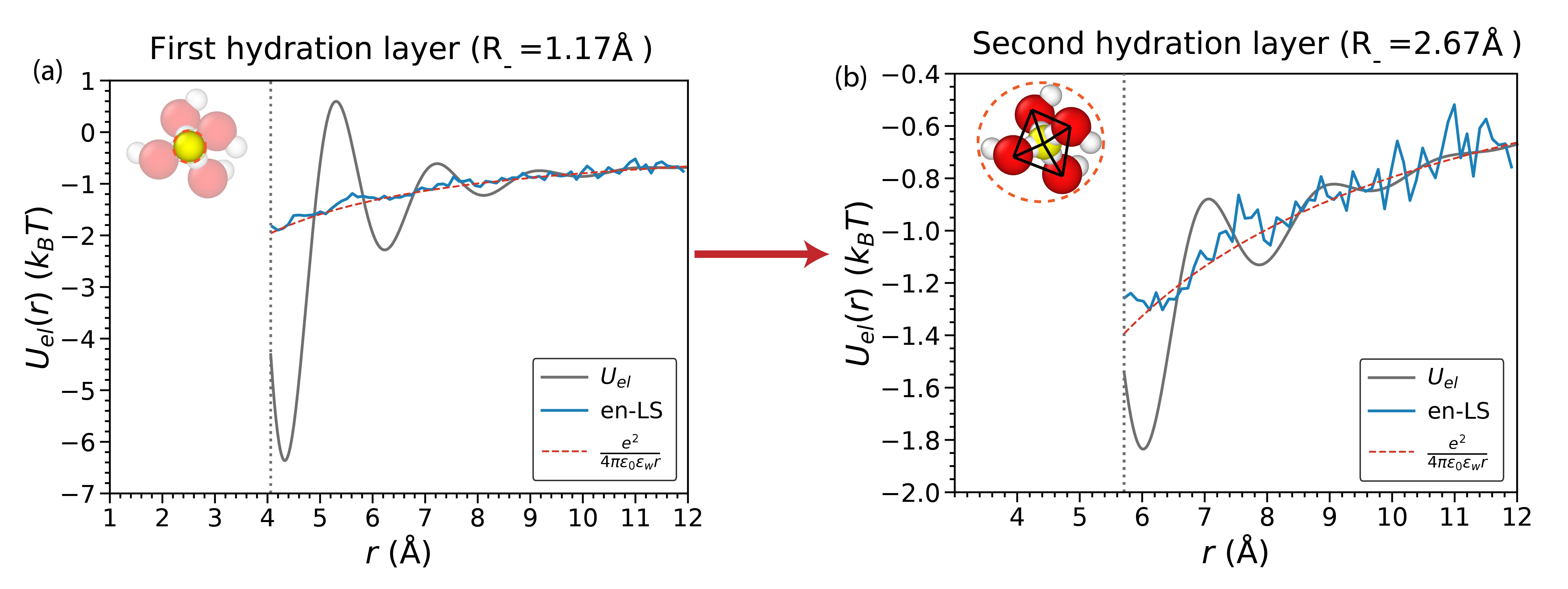}
    \caption{
    Here the water molecules in the first hydration shell of the anion form a tetrahedra and are immobile for the entire duration of the simulation. 
    $U_{el}(r)$ for en-LS considering $R_-$ as (a) 1st hydration shell (b) second hydration shell. 
    }
    \label{fig:uel_en-LS}
\end{figure*}

\subsection{Discussion}\label{SubSec:Dicussion}
In order to test these results we conducted MD simulations considering Na$^+$ and Cl$^{-}$ within OPLS-AA\cite{Jorgensen1996} and KBFF\cite{weerasingheKirkwoodBuffDerived2003} force fields as well as artificial cation/anion pairs, labelled en-XY, where X,Y are either Small(S), Medium(M) or Large(L) ion radius, thus enabling a systematic study of the radius dependence in Eq.~\ref{Eq:Coulomb_new_charge}. The range of radius investigated are shown in Table~\ref{tab:ion_pairs}. Water was modeled with SPC/E. Table~S1 provides all the parameters. The simulations employed HOOMD-Blue\cite{AndersonMe2008a, andersonHOOMDbluePythonPackage2020} through HOODLT\cite{UpahTravesset2023}. The pmf was computed using WHAM\cite{Kumar1992a}, see details in SI, and $U_{el}$ obtained by subtracting $U_{PMF}(r)$ from Eq.~\ref{Eq:pmf}. Fig.~\ref{main:fig:u_el:full} shows the pmf obtained with OPLS-AA. The first minima is a Contact Pair(CP), equivalent to a Bjerrum pair, with cation and anion in contact. The second and third minima: SP, 2SP, are anions and cations sharing 1, 2 water molecules. 

The parameters $k_s$, see Eq.~\ref{Eq:Coulomb_params} and $\xi, \Theta$, see Eq.~\ref{Eq:Coulomb_residue}, only depend on the water model. For SPC/E those are:
\begin{equation}\label{Eq:actual:params}
     \nu=-3.301, \kappa=0.599,\quad \xi= 2.389,\Theta= -2.200 ,
\end{equation}
where $\nu,\kappa$ have dimensions of \AA$^{-1}$ and $\xi, \Theta$ are dimensionless. Both $\nu$ and $\kappa$ are calculated in Ref.~\cite{kakkarWaterDielectricFunction2025} and we use these values here without modification. Ref.~\cite{kakkarWaterDielectricFunction2025} also  
quotes $\xi=14.3,\Theta=-0.33$, but these parameters seem inaccurate, so we adjusted them to the values in Eq.~\ref{Eq:actual:params}. The reason for this discrepancy is probably that residues are very sensitive to the analytical continuation used for $\epsilon_l(k)$. In any case, thi important issue will be explored elsewhere. The values of the other parameters Eq.~\ref{Eq:Coulomb_new_charge} are obtained from the formulas in Eq~\ref{Eq:Coulomb_params} and are provided in Table~S2.

\begin{table}[t]
\centering
\caption{Values of $R_{+},R_{-},R$ from pcf and approximate formula (af), see text and SI, Eq.~S57.}
\label{tab:ion_pairs}
\begin{tabular}{lcccccc}
\hline
\hline
Model & $R_{+}$ (\AA) & $R_{-}$ (\AA) & $R$ (\AA) & $R_{+}^{\text{af}}$ (\AA) & $R_{-}^{\text{af}}$ (\AA)  & $R^{\text{af}}$ (\AA)\\
\hline
OPLS-AA & 2.48 & 2.18 & 4.66 & 2.33 & 2.25 & 4.58 \\
KBFF    & 2.33 & 2.18 & 4.51 & 2.28 & 2.23  & 4.52 \\
en-MM   & 2.78 & 1.73 & 4.51 & 2.71 & 1.60 & 4.31 \\
en-SL   & 1.88 & 2.48 & 4.36 & 1.90 & 2.45 & 4.35 \\
en-LS   & 3.53 & 2.18 & 5.71 & 3.48 & 1.00   & 4.48 \\
en-SS   & 1.88 & 2.18 & 4.06 & 1.90 & 1.00  & 2.90  \\
en-LL   & 3.53 & 2.33 & 5.86 & 3.48 & 2.45 & 5.93  \\
\hline
\hline
\end{tabular}
\end{table}

The definition of $R$ and the parameters in Eq.~\ref{Eq:actual:params} completely determine the pmf. Fig.~\ref{fig:u_el} shows four cases, and a few more are included in SI. Overall, the results are in excellent agreement, except for the magnitude of the first minimum, which for cases a), b) and c) is slightly off, One should note, however, that the difference is of about $0.5 k_B T$ and most likely is sensitive to the short-range LJ potential.

Fig.~\ref{fig:uel_en-LS} shows the case of a small anion. Although such a small anion is not realizable in nature, it provides an important test in our study. It becomes clear that there is a major discrepancy with the simulation in Fig.~\ref{fig:uel_en-LS}(a). In this anion, the hydration shell is a regular tetrahedra of water molecules, which remain bound and fixed for the entire duration of the simulation. Therefore, the first hydration shell must be considered as part of the ``bare'' ion, and the actual radius $R$ should be given by the second hydration shell. With this modification the pmf is well described by Eq.~\ref{Eq:U_el}, see Fig.~\ref{fig:uel_en-LS}(b). Note that the first minimum is off by just $0.4 k_B T$.

\section{Conclusions}\label{Sect:Conclusions}

In summary, within the assumptions stated explicitly in Sect~\ref{Sect:Intro:SubSect:Scope}, we have derived the exact form for the Coulomb law for charges of arbitrary radius immersed in a medium described by a longitudinal dielectric function $\varepsilon_l(k)$. The result, which we regard as the most important contribution in this paper, is given by Eq.~\ref{Eq:U_el}, with parameters defined by the formulas in Eq.~\ref{Eq:Coulomb_params}.

Compared to the result for point charges Eq.~\ref{Eq:Coulomb:no_radius}, the oscillatory terms are dependent on ``the gap'' distance $r-R_1-R_2$ rather than the center to center distance $r$. This additional dependence on $R_1,R_2$ is not possible to derive from results for point charges. For example, in Ref.~\cite{chenNonlocalDielectricResponse2025} the dielectric function in a salt solution is expressed as
\begin{equation}
    \varepsilon(k)=\frac{4\pi}{k_B T k^2}\sum_{j} n_j q_j q^{at}_j+\varepsilon_l(k)\stackrel{\lim_{n_j\rightarrow 0}}{=} \varepsilon_l(k)
\end{equation}
that is, at zero salt concentration it reduces to the longitudinal water dielectric function. Now, it is not possible using Eq.~\ref{Eq:phi_r_ext} to obtain our main result Eq.~\ref{Eq:U_el}, as the dielectric function $\varepsilon_l(k)$ does not have any knowledge of the ion diameters, as it is a function of the liquid water phase and can only depend on properties of the water molecule. Further, our results show that in solvents described by rigid molecules, the electrostatic potential and energy are independent of the actual distribution within the radius of the charge, provided that is spherically symmetric. As Shown 
in Eq~\ref{Eq:substitution} the only correct charge describing a rigid solvent model is a spherical shell located at the hydration layer boundary. 

We tested our results with MD simulations in SPC/E water, see Fig.~\ref{fig:u_el}, with excellent agreement, thus demonstrating that the oscillations obtained in MD simulations, both ours and for example Ref.~\cite{Hess2006,Fennell2009}, are accounted by the longitudinal dielectric function $\epsilon_l(k)$. Here we should mention that the actual poles and residues were calculated in Ref.~\cite{kakkarWaterDielectricFunction2025} and, while the value of the poles is used as quoted in that reference, the residue had to be modified. The values used here are given in Eq.~\ref{Eq:actual:params}. The origin of such a discrepancy is unknown at this point and needs to be understood for a truly first principle calculation.

The results presented are exact within the 
assumptions made in the model, which are discussed in Sect~\ref{Sect:Intro:SubSect:Scope}. In comparing with actual experiments, the major assumption made is the description of both solvent and charges as rigid, i.e. ignoring molecular polarizability. The most important consequence of lifting such an assumption and including polarizability is that the electric potential will depend on the actual charge distribution within the ion. How large will this effect be and how to incorporate within our model is an important problem, but it is beyond the scope of this paper.

Our study provides a natural description of a general electrolyte solution in terms of free charges, consisting of the bare ion and its hydration shell interacting through Eq.~\ref{Eq:U_el}, with additional dipole species, i.e Contact or Bjerrum pairs, reminiscent of the approach developed in Ref.~\cite{Fisher1993} to describe Coulomb criticality. In any case, a full description of electrolytes will be sought elsewhere.

Of course, implications for this work are of interest to many fields. Our own motivation was driven by the implication of the oscillatory nature of short-range electrostatics at the nanoscale, as it may provide a major role in the assembly in interfaces, macro-ions, and nanoparticles\cite{travessetNanocrystalProgrammableAssembly2024}. An interesting case is the assembly of charged nanoparticles as a function of pH\cite{nayakValencefreeOpenNanoparticle2026}, which is not explained from simple models of electrostatic interactions.

\section*{Supporting Information}
The Supporting Information  contains the following files: (i) the complete derivation of the electric potential of a single charge of finite radius in a medium described by $\epsilon_l(k)$; (ii) the derivation of the electrostatic free energy for ${\cal N}$ charges, including the proof that all three- and four-body contributions vanish; (iii) simulation details, including force-field parameters for all ion models and SPC/E water (Table~S1) and the computed parameters entering Eq.~\ref{Eq:U_el} for each system (Table~S2); (iv) the computation of the pair correlation functions used to define $R_+$ and $R_-$; (v) the approximate analytical formula for $R_+$, $R_-$ and $R$; (vi) the calculation of the potential of mean force by WHAM and by direct integration of the mean force, with a comparison of both methods; (vii) additional comparisons between simulated and analytical $U_{el}(r)$ for the en-SS and en-LL systems; and (viii) a discussion of the first versus second hydration shell in defining the effective ion radius.

\section*{Author Information}
\subsection*{Corresponding Author}
Alex Travesset -- Department of Physics and Astronomy, Iowa State University and Ames National Laboratory, Ames, Iowa 50011, United States; Email: trvsst@ameslab.gov
\subsection*{Authors}
Prapti Kakkar -- Ames National Laboratory, and Department of Chemical and Biological Engineering, Iowa State University, Ames, Iowa 50011, United States
\subsection*{Notes}
The authors declare no competing financial interest.

\section*{Acknowledgments}
Research supported by the U.S. Department of Energy (U.S. DOE), Office of Basic Energy Sciences, Division of Materials Sciences and Engineering. Ames National Laboratory is operated for the U.S. DOE by Iowa State University under Contract DE-AC02-07CH11358. This work used EXPANSE and BRIDGES2 through allocation MCB140071 from the Advanced Cyberinfrastructure Coordination Ecosystem: Services  Support (ACCESS) program\cite{Boerner2023}, supported by NSF grants 2138259, 2138286, 2138307, 2137603, and 2138296.

\section*{Data Availability Statement}
The data used in this paper are available free of charge at the DataShare repository at Iowa State University \url{https://www.lib.iastate.edu/collections/datashare-isu-data-repository} with the digital object identifier: (we will provide the link soon).

\printbibliography

\end{document}